# Domain Dynamics in Ultra-thin van der Waals Layered Ferroelectric $CuInP_2S_6$

Roshan Padhan[1,2], Pinki Malik[1], Thuc T. Mai[3,4], Michael A. Altvater,[3,4] Dhiren K. Pradhan[5], Monika Bhakar[1], Rohit R. Srivastava[1], Ralu Divan[6], Anirudha V. Sumant[6], Daniel Rosenmann[6], Michael A. Susner[3*], Rahul Rao[3*] and Nihar R. Pradhan[1*]

*[1]Layered Materials and Device Physics Laboratory, Department of Chemistry, Physics and Atmospheric Science, Jackson State University, Jackson, MS 39217 USA*
*[2]Department of Electrical and Computer Engineering and Computer Science, Jackson State University, Jackson, MS 39217 USA*
*[3]Foundational Technologies Directorate, Air Force Research Laboratory, Wright- Patterson Air Force Base, OH 45433 USA*
*[4]AV Inc., Dayton, OH 45432*
*[5]Department of Electrical and System Engineering, University of Pennsylvania, Philadelphia, PA 19104 USA*
*[6]Center for Nanoscale Materials (CNM), Argonne National Laboratory, Lemont, IL 60439 USA*

*Corresponding author E-mail: nihar.r.pradhan@jsums.edu, michael.susner.1@us.af.mil, rahul.rao.2@us.af.mil

## Abstract:

Van der Waals layered $CuInP_2S_6$ (CIPS) has emerged as an excellent two-dimensional (2D) ferroelectric material. However, understanding its intrinsic ferroelectric behavior at reduced thickness remains challenging due to strong depolarization and surface-related effects in ultrathin flakes. In this work, we systematically studied the thickness-dependent (2 – 80 nm) ferroelectric properties of mechanically exfoliated CIPS flakes on Au- and few layer graphene (FLG)-supported substrates using piezoresponse force microscopy (PFM). We observed a simultaneous decrease in domain size and increase in domain density with reduction in flake thickness, as well as a decrease in both PFM phase and amplitude. In addition, vertically stacked FLG/CIPS devices were fabricated to investigate the domain dynamics in the CIPS flakes through frequency-dependent polarization–electric field (P–E) loops, current density–electric field (J–E) curves, and Positive–Up–Negative–Down (PUND) measurements. The measurements allowed the tracking and understanding of domain dynamics (driven by $Cu^+$ ion diffusion) during field-driven polarization switching and evolution of ferroelectric domain distributions in the ultrathin CIPS flakes.

Among the emerging family of two-dimensional (2D) van der Waals (vdW) materials, $CuInP_2S_6$ (CIPS) has attracted considerable attention for its robust out-of-plane ferroelectricity at room temperature.[1–3] Structurally, CIPS belongs to the layered metal chalcophosphate family ($ABP_2X_6$, where A and B are metals and X = S or Se), in which each layer consists of a phosphorous and chalcogen octahedral cage ($P_2X_6$) containing $Cu^+$ and $In^{3+}$ ions.[4–6] Unlike conventional perovskite ferroelectrics, where polarization originates from the displacement of transition metal cations within oxygen octahedra, ferroelectricity in CIPS arises from the $Cu^+$ ions which are dynamically distributed among several energetically stable lattice sites, creating a non-centrosymmetric crystal geometry with concomitant spontaneous out-of-plane polarization.[3,5,7,8] The paraelectric-ferroelectric transition temperature ($T_C$) in CIPS is ~315 K, and can be raised to ~340 K in Cu-deficient CIPS[9,10] wherein $Cu^+$, $In^{3+}$, and vacant sites necessary for charge balance form a cation liquid above 520 K and phase segregate into CIPS and paraelectric IPS (i.e. $In_{4/3}P_2S_6$) domains upon cooling. Both the specific composition and the kinetics of the transition determine the domain morphology.[10,11]

Recent theoretical and experimental studies suggest that $Cu^+$ ions can access multiple metastable lattice configurations, including quasi-interlayer positions near the vdW gap; these configurations give rise to an unconventional multi-level energy landscape and ferroionic-polarization that distinguishes CIPS from other classical ferroelectric materials.[5,11] Owing to this unique ionic switching mechanism, CIPS exhibits rich polarization dynamics, including thickness-dependent domain evolution, unusual switching pathways, and strong electromechanical coupling.[12–14] However, as the crystal thickness approaches only a few nanometers, domain size reduction, substrate-induced electrostatic interactions, and increasingly pronounced strain gradients cause depolarization and significantly affect the ferroelectric response of the material.[7,12–15] Moreover, the enhanced strain gradients in ultrathin flakes can promote flexoelectric polarization, which complicates the measurement of ferroelectric properties through techniques such as piezoresponse force microscopy (PFM).[7,14] Consequently, reliably distinguishing intrinsic ferroelectricity from measurement artifacts is essential to understand the fundamental polarization physics of ultrathin CIPS. Advanced approaches such as Dual AC Resonance Tracking (DART-PFM) and Switching Spectroscopy PFM (SS-PFM) can improve measurement sensitivity by decoupling the true electromechanical response from electrostatic and charge-injection artifacts.[14] However, when ultrathin CIPS flakes are directly supported on conventional conducting (i.e. metal coated) substrates such as Au, substrate-induced roughness, local strain, and roughness induced crosstalk can substantially reduce the signal-to-noise ratio of the PFM response.[16,17] Engineering the supporting interface provides an effective strategy for improving the reliability of nanoscale ferroelectric characterization. Few-layer of graphene (FLG) offers several advantages in this regard, including an atomically flat surface, excellent electrical conductivity, mechanical flexibility, and a chemically inert vdW interface. By minimizing substrate roughness, reducing interfacial strain, and suppressing unwanted electrostatic screening, FLG can provide a more suitable platform for probing the intrinsic ferroelectric properties of ultrathin layered materials.[15,16]

In this work, we systematically investigate the thickness-dependent ferroelectric behavior of mechanically exfoliated Cu-deficient CIPS ($Cu_{0.4}In_{1.3}P_2S_6$) flakes with thicknesses down to 2 nm using PFM. We first examined the evolution of domain morphology, phase contrast, piezoresponse amplitude, and local switching characteristics for flakes thicknesses from 80 nm to 10 nm on Au-coated $Si/SiO_2$ substrates. For flake thicknesses less than 10 nm, we switched to a FLG-supported platform to suppress substrate-induced artifacts and enable the visualization of ferroelectric domains in CIPS flakes as thin as 2 nm. Furthermore, we investigated the domain dynamics in the CIPS flakes through frequency-dependent polarization–electric field (P–E) loops, current density–electric field (J–E) curves, and Positive–Up–Negative–Down (PUND) measurements. Our measurements revealed the $Cu^+$-ion-mediated evolution of ferroelectric domain distributions across ultrathin CIPS flakes. By tracking domain dynamics during field-driven polarization switching, we demonstrate stable domain control at the nanoscale.

Single crystals of Cu-deficient CIPS were mechanically exfoliated on a conducting Au-coated $SiO_2/Si$ substrate, and regions with varying thickness were optically identified by their color contrast on the Au-coated substrate. An optical image is shown in **Figure S1**, along with a representative Raman spectrum collected at room temperature, exhibiting peaks that correspond well with $Cu_{0.3}In_{1.3}P_2S_6$.[18,19] **Figure 1a** shows a representative exfoliated flake featuring regions

R1, R2 and R3 with thicknesses ~80 nm, ~25 nm and ~10 nm, respectively. **Figure 1b** shows the height profile line scans from the corresponding AFM topography image. Next, we investigated the ferroelectric properties of the exfoliated flakes using PFM.[6,12–14] **Figures 1c and 1d** show the amplitude and phase signals from the PFM measurement, respectively. Firstly, the contrast in the PFM phase maps reveal the out-of-plane polarizations in the domains. Secondly, distinct CIPS and IPS regions are visible owing to the segregation between the two phases in Cu-deficient CIPS.[20,21] As expected, we only observe ferroelectric domains in the CIPS regions at room temperature and no phase signal was observed in the paraelectric IPS regions. The PFM phase and amplitude images from a thinner flake (8 nm-thick) also show high-density domains similar to those in the 10 nm-thick flake shown in **Figure 1d** (**Supplementary Figure S2**). The corresponding bias-dependent switching phase and amplitude loops for regions R1, R2 and R3 were measured using switching spectroscopy PFM, displaying well-defined butterfly loops (**Supplementary Figure S3).**

The PFM amplitude signals collected from the different regions show a significant thickness dependence.[5,6] Our results indicate that the PFM response is much stronger in thicker flakes and progressively weakens as the thickness decreases.[6,7] This is evidenced by the gradual decrease in the phase contrast between the domains, which decreases from $110^0$ to $80^0$ to $40^0$ across regions R1, R2, and R3, respectively (**Supplementary Figure S4)**. For ultrathin flakes (< 10 nm), depolarization field caused by the roughness of the Au substrate limited the domain contrast, preventing us from obtaining clear domain images (**Supplementary Figure S5**). To mitigate this, we placed the exfoliated CIPS flakes onto few-layered graphene (FLG). The FLG/CIPS heterostructures were fabricated on the Au-coated $Si/SiO_2$ substrate using a dry transfer technique as detailed in the Methods section.[22,23] **Figures 1e** and **1f** show the AFM topography images of the exfoliated ultrathin CIPS flakes with thicknesses ranging from 2 – 8 nm on 20 nm-thick FLG, and **Figures 1g** and **1h** display the corresponding PFM images with distinct domain structures clearly visible in the 8 nm and 7 nm thick flakes. In contrast, the thinnest flake (2 nm, bottom right regions in **Figures 1f** and **1h**) did not exhibit a clear domain morphology. Optical images detailing the fabrication of the Au/FLG/CIPS heterostructures in Figures **1e** and **1f** are presented in **Supplementary Figures S6 and S7** respectively.

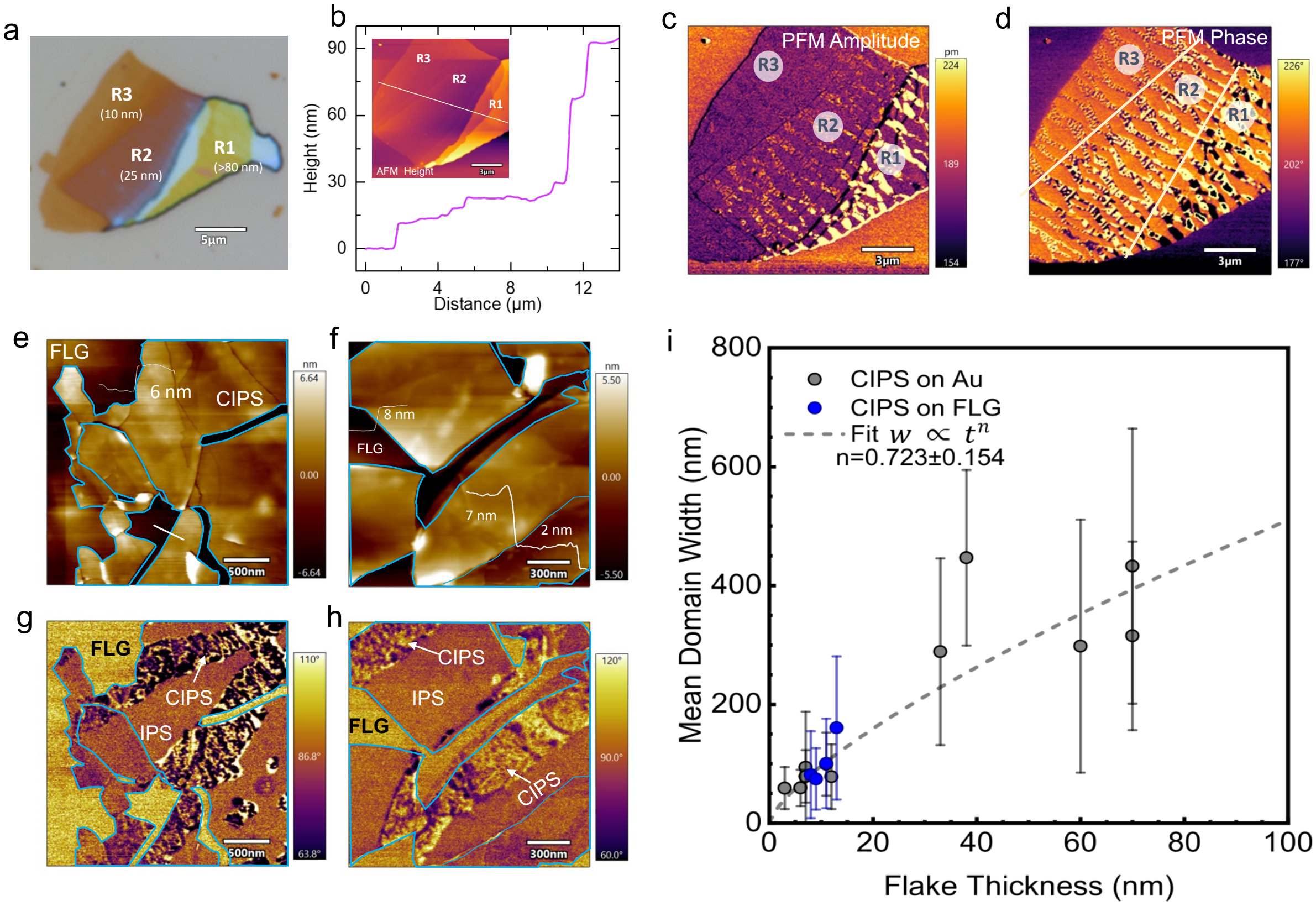

**Figure 1 | PFM Characterization of CIPS flakes with varying thickness.** **a** Optical image of an exfoliated flake on Au-coated $SiO_2$ substrate. The contrast in colors in three different regions (R1, R2 and R3) correspond to 80 nm, 25 nm and 10 nm thickness, respectively. **b** Height profile of the flake along the dashed line in the inset AFM topography image, showing the step heights across regions R1, R2, and R3. **c** Corresponding PFM Amplitude and **d** phase image from the flake. **e** and **f** Topography image of CIPS flakes with thicknesses ranging from 2 – 8 nm, transferred onto a 20 nm-thick FLG flake on a Au-coated $SiO_2$ substrate. **g, h** Corresponding PFM images. **i** Mean domain width as a function of flake thickness. The dashed line shows a power law fit with an exponent n = 0.723 +/- 0.154.

The PFM maps shown in Figure 1 and Figures S2, S5 indicate a strong dependence of the domain size on thickness. We extracted the average ferroelectric domain size from the PFM phase maps using the mean linear intercept method along various directions to accommodate the irregular shapes of the mosaic domain motif in CIPS (**Supplementary Figure S8**).[24,25] The resulting average domain width is plotted versus thickness for flakes exfoliated on Au and on FLG in **Figure**

**1i** with error bars reflecting the variance in the measurement statistics (**Supplementary Figure S8**). A fit to the data shows the characteristic domain width scales with thickness as $w \propto t^n$ with n=0.723±0.154, exceeding the expected n=0.5 from the Landau-Lifshitz-Kittel (LLK) theory which assumes sharp domain walls with uniform surface energy density and thickness-independent saturation polarization and dielectric susceptibility.[26,27] The larger scaling exponent is consistent with previous reports on pure-phase CIPS[28,29] and indicates a fundamental difference in the thermodynamics driving domain equilibration in 2D CIPS compared to conventional 3D ferroelectric materials. Screening of the depolarization field by out-of-plane $Cu^+$ ion motion cannot explain the increased exponent alone. In CIPS, weak dipole interactions and mobile $Cu^+$ ion vacancies allow domain walls to wander laterally within the plane, roughening domain walls and increasing their fractal dimension.[28,30] It has been noted that in-plane ion motion and a structural phase transition may also relate to the anomalous thickness-dependence of the dielectric function in the regime probed here.[31,32] Furthermore, interactions are weak across the vdW gap in 2D materials; which itself can exhibit a dependence on film thickness and boundary conditions.[33,34] The data in **Figure 1i** shows that as a result of these complex interactions, as CIPS gets thinner, it rapidly becomes energetically less expensive to proliferate and broaden domain walls.

To investigate the dynamics of polarization switching in the exfoliated CIPS flakes, we measured the frequency- and electric field-dependence of bipolar P–E hysteresis loops. In these measurements, the application of alternating (AC) electric fields allows us to decouple ferroelectric domain wall dynamics from out-of-plane $Cu^+$ ion diffusion. The experiments were conducted in our scanning probe setup, with the exfoliated CIPS flakes (with thicknesses ranging from 21 nm to 95 nm) sandwiched between FLG (on top) and Au (on the bottom) in a parallel plate configuration[35,36]. The device fabrication and measurement scheme is shown in **Supplementary Figure S9**. The applied electric field range was limited to a comparable value of coercive field ($E_c$) to prevent dielectric breakdown. **Figures 2a and 2b** show an optical image and AFM topography map of the heterostructure, respectively. The corresponding height profiles (**Figure 2c**) show the thicknesses of the CIPS and FLG flake to be 21 nm and 15 nm, respectively. **Figure 2d** displays the P-E hysteresis loops recorded at a fixed frequency of 1000 Hz while varying the electric field sweep range. The hysteresis loop progressively widens with increasing electric field amplitude, indicating the gradual development of ferroelectric hysteresis response. In addition to the field strength, the ferroelectric response of CIPS exhibits a pronounced dependence on the frequency of the applied electric field. **Figure 2e** shows the evolution of the P-E hysteresis loops over a frequency range from 400 Hz to 5000 Hz at a fixed electric field of 100 MV/m. The frequency dependence of the loops reflects the dynamic response of ferroelectric domain switching. At higher frequencies, reduced loop opening occurs because domain walls and polar nanoregions have limited mobility and lag the rapidly alternating electric field. This frequency-dependent drop in polarization is a hallmark of ferroelectric behavior. It is worth noting that we did not observe a saturated ferroelectric hysteresis loop because the measured loop includes contributions from integrated leakage current and capacitance in addition to the ferroelectric polarization.

Further insight into the dynamics of the ferroelectric response in CIPS was obtained by analyzing the maximum polarization ($P_{max}$) and remanent polarization ($P_r$) from the measured P-E loops. As shown in **Figure 2f**, both $P_{max}$ (left axis in **Figure 2f**) and $P_r$ (right axis in **Figure 2f**) increase monotonically with the electric field sweep range, indicating progressive polarization and enhanced retention of switchable polarization. Conversely, for a fixed sweep range of 100 MV/m, $P_{max}$ does not change significantly with increasing frequency (up to 5000 Hz), suggesting that it is primarily governed by the magnitude of the applied electric field (**Figure 2g**). However, $P_r$ decreases with increasing frequency, as the shorter field duration limits domain nucleation and growth, resulting in incomplete polarization reversal. The enhanced $P_r$ at lower frequencies (<1000 Hz) reflects more efficient domain-wall motion and switching, highlighting the role of domain dynamics in the ferroelectric response in CIPS.

The results presented in **Figure 2** indicate that the switching kinetics in CIPS largely depend on the field-driven migration of $Cu^+$ ions among multiple energetically accessible sites within the CIPS lattice, including intralayer positions and quasi-interlayer sites near the vdW gap.[37–39] At higher frequencies, the duration of the applied electric field within each cycle is relatively short, limiting the extent of $Cu^+$ ion displacement. Under these conditions, $Cu^+$ ions predominantly undergo localized intralayer motion, oscillating between nearby metastable positions within the sulfur octahedral framework.[38] Such restricted ionic movement results in incomplete polarization reversal, yielding a smaller remanent polarization and a comparatively narrow hysteresis loop (**Figures 2e** and **2g**). In contrast, at lower frequencies, the electric field persists for a longer time during each cycle, providing sufficient driving force and time for $Cu^+$ ions to overcome local potential barriers.[7] This facilitates not only intralayer redistribution of $Cu^+$ ions but also their migration toward higher-energy sites closer to the vdW gap. The increased participation of these deeper ionic states enhances polarization retention after removal of the external field, leading to a pronounced widening of the P–E hysteresis loop. A similar effect is observed upon increasing the magnitude of the applied electric field, where the stronger electrostatic force enables $Cu^+$ ions to surmount larger migration barriers and access quasi-interlayer sites.[40] Consequently, both reduced frequency and increased field amplitude promote enhanced ionic displacement, resulting in larger loop opening and increased remanent polarization.[39,40]

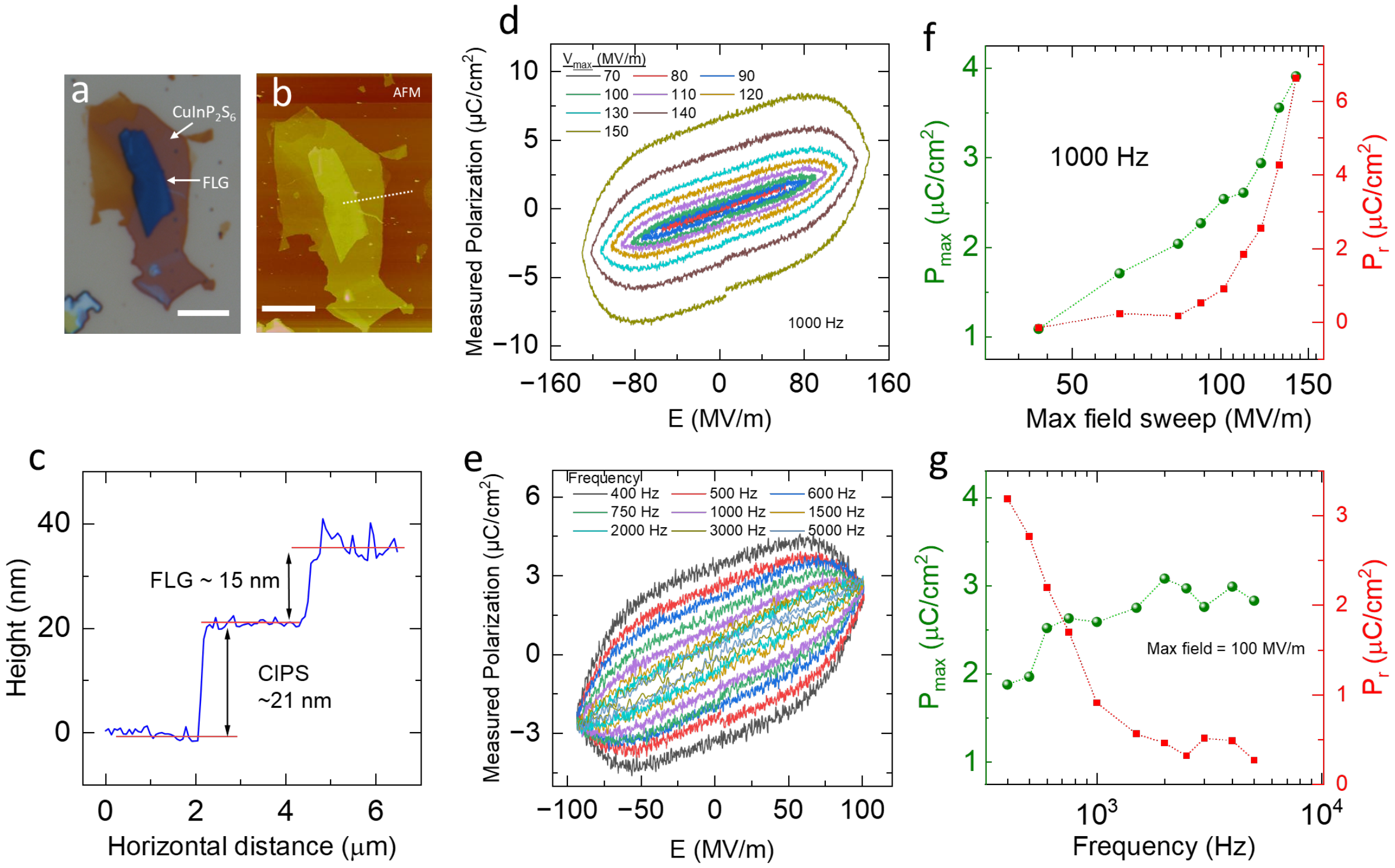

**Figure 2 | Frequency- and electric-field dependent PE loops:** **a** Optical image of a thin-layered CIPS flake with FLG stacked on top (Scale bar is 6 μm), **b** AFM height topography on the FLG/CIPS/Au stack (Scale bar is 6 μm), **c** AFM height profile across the dashed line in **b**, **d** Bipolar polarization loops (P-E) measured at different electric field sweep ranges at a fixed frequency of 1000 Hz, **e** Frequency dependence of the P-E loops at a fixed field sweep-range of 100 MV/m, **f, g** maximum polarization ($P_{max}$) and remnant polarization ($P_r$) as a function of electric field sweep range and frequency of the field.

We also performed current density–electric field (J–E) measurements on the same FLG/CIPS heterostructure shown in **Figure 2a**. Unlike P-E loops, J-E curves provide insights into the transient switching current and the electric field at which the polarization reversal occurs.[7,35] **Figure 3a** presents the J–E characteristics, where two pronounced current peaks are observed near the coercive fields during both forward and reverse field sweeps. These current maxima correspond to polarization switching events and are a characteristic of ferroelectric behavior, arising from the transient displacement current associated with rapid dipole reorientation.[7,37] The frequency dependence of the J–E response is illustrated in **Figure 3b**, revealing a strong influence of the excitation frequency on both the magnitude and hysteresis of the current density.[35,37] As the frequency of the applied electric field increases, the hysteresis in the current density loop progressively diminishes, consistent with reduced polarization switching efficiency at shorter field durations.[41] Notably, despite the narrowing of the hysteresis, the peak current density increases with increasing frequency.[41] For a fixed electric field sweep range of 300 MV/m, the maximum current density rises from approximately 15 $A/cm^2$ at 50 Hz to nearly 45 $A/cm^2$ at 5 kHz. A similar frequency-dependent evolution of the J–E hysteresis and peak current density is consistently observed across multiple CIPS flakes with thicknesses of 21 nm, 41 nm, 45 nm, and 65 nm, as shown in **Figure 3c**, indicating that this behavior is intrinsic to the ferroelectric properties of CIPS and is not limited to a specific thickness or device.[37,41]

To decouple the true polarization switching in CIPS from leakage and capacitive contributions, we performed Positive–Up–Negative–Down (PUND) measurements with the same setup used for the P-E and J-E loop measurements. PUND measurements provide a time-resolved probe of polarization dynamics by using a sequence of voltage pulses with identical amplitude and pulse width, providing a time resolved probe of polarization dynamics that separated switchable polarization from non-switching background currents.[42,43] In a typical PUND sequence, two successive voltage pulses of identical polarity are first applied in the positive direction, followed by two identical pulses of opposite polarity. The first pulse of each polarity induces polarization switching and contains both the switchable polarization from ferroelectric domains and capacitive/leakage contributions, whereas the second pulse captures primarily the non-switching capacitive and leakage contributions. As illustrated in **Figure 3d**, the polarization components extracted from the PUND sequence are denoted as $P^*$, $P_r^*$, $P^\wedge$, $P_r^\wedge$ corresponding to the total and remanent polarization measured during the first and second positive and negative pulses, respectively.[43] The net switchable polarization (±dP) is obtained by subtracting the non-switching polarization component from the total polarization, i.e., $dP = P^{*} - P^{\wedge}$. The presence of well-defined and symmetric +dP and −dP components confirm that the measured response originates from reversible polarization switching rather than leakage or capacitance, thereby providing direct evidence of ferroelectric behavior in the CIPS device.[42,43] **Figure 3e** presents the extracted +dP and -dP polarization values as a function of pulse width ($P_w$) for the 38 nm thick CIPS flake, measured at different pulse amplitudes and with the pulse delay fixed at 100 µs. Both polarization branches exhibit a monotonic increase with increasing pulse width, reflecting the time-dependent nature of polarization switching. A similar device presented in **Supplementary figure S10** shows saturated dP values as a function of pulse width. Such pulse-width-dependent enhancement of the switched polarization is a characteristic signature of ferroelectric materials and is consistent with field-driven domain or dipolar reorientation kinetics. **Figure 3f** summarizes the remnant polarization extracted from the PUND measurements for both polarities as a function of the applied electric field at various pulse widths ranging from 30 µs to 60 µs. An increase in remnant polarization with increasing electric field amplitude is observed for all pulse widths, indicating progressive activation of polarization switching as the applied field approaches and exceeds the coercive field. Moreover, longer pulse widths consistently yield higher values of remnant polarization, underscoring the combined role of electric field strength and temporal duration in stabilizing the switched polarization state.[42]

To summarize, we systematically investigated the thickness-dependent (down to 2 nm) evolution of ferroelectric domains and the polarization switching dynamics in mechanically exfoliated Cu-deficient CIPS flakes. PFM measurements revealed an increase in domain density and decrease in average domain size with a reduction in thickness, as well as reduced piezoresponse amplitude and phase. Analysis of the domain widths revealed a scaling exponent of $n = 0.723$, exceeding the conventional Landau-Lifshitz-Kittel prediction and highlighting the unconventional domain energetics of CIPS. Moreover, frequency- and field-dependent measurements (P-E, J-E, and PUND) on FLG/CIPS/Au parallel plate type devices reveal strongly AC-field- and time-dependent polarization switching. These results confirm reversible polarization and highlight the contribution of field-driven $Cu^{+}$ ion migration to the switching dynamics. Together, these findings establish a connection between thickness-dependent domain morphology and polarization-switching kinetics, demonstrating an effective approach for characterizing ultrathin van der Waals ferroelectrics. This work advances the understanding of coupled ionic and ferroelectric behavior in CIPS providing a foundation for exploring thickness-engineered polarization states in low-dimensional memory and neuromorphic devices.

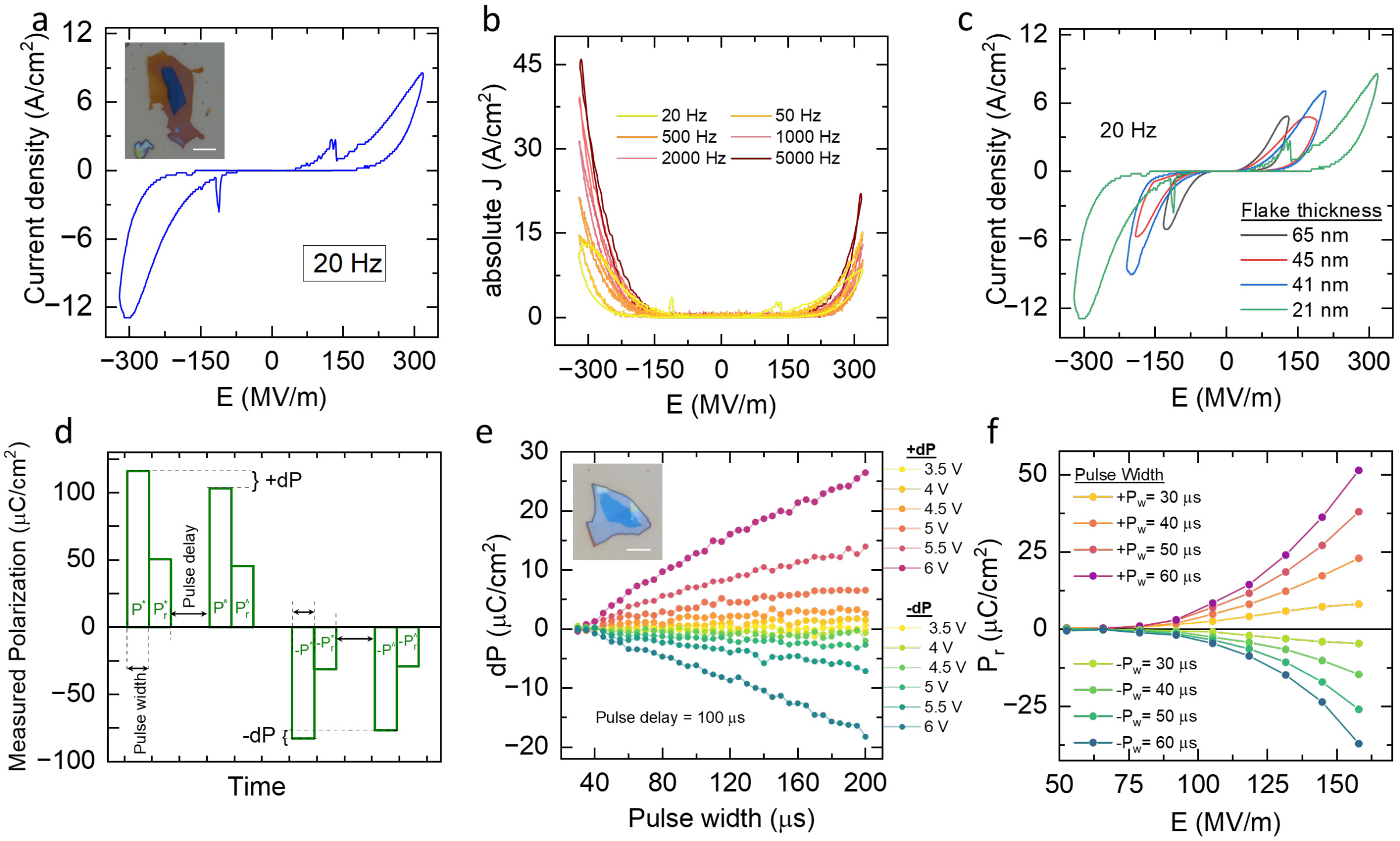

**Figure 3. Electrical characterization of intrinsic ferroelectricity in CIPS: a** Switching current loop (J-E hysteresis) measured on a FLG/CIPS heterostructure at a sweep frequency of 20 Hz (inset: optical image of the measured flake; scale bar: 6 μm), **b** Current loops collected at different frequencies, **c** current loops from CIPS flakes with varying thicknesses, collected at a constant frequency of 20 Hz, **d** Typical PUND characteristics from an exfoliated CIPS flake. The pulse width $P_w$, pulse delay $P_d$, +dP and –dP are indicated in the figure, **e** +dP and –dP obtained from the PUND measurement on a 38 nm CIPS flake with increasing pulse width and applied voltage (inset shows the optical image of the corresponding flake, scale bar is 8 μm), **f** $P_r$ obtained from the PUND measurement as a function of electric field at different pulse widths ($P_w$).

## 5. Acknowledgment

This work was supported by the US DoW award # W911NF2510121. NRP acknowledges the instrument award # W911NF-24-1-0345 for the atomic force microscope used for the PFM study. N.R.P. and R.P. acknowledge the U.S. Department of Energy, Office of Science, Office of Basic Energy Sciences program under Award Number DE-SC0024072 for the support to use 2D materials stacking station and the Air Force Research Laboratory, Award # FA8650-20-2-5853. R.R., M.A.S., T.T.M. and M.A.A. acknowledge funding support from the US. Air Force Office of Scientific Research LRIR grant no. RX26COR010. The authors acknowledge that work performed at the Center for Nanoscale Materials at Argonne National Laboratory, a U.S. Department of Energy Office of Science, User facility, was supported by the U.S. DOE, Office of Basic Energy Sciences, under Contract No. DE-AC02-06CH11357. Materials growth was performed at the Air Force Research Laboratory, Foundational Technologies Directorate, under Air Force Office of Scientific research (AFOSR) grant LRIR 26RXCOR010.

## Author Contributions

N.R.P conceived the idea and N.R.P, R.R supervised the project. R.P, P.M, R.R.S, M.B setup the experiments with assistance of R.D, A.V.S and D.R. All material synthesis was carried out by T.M, M.A.S, M.A.A and R.R. R.P performed all electrical characterization with the help of D.K.P and R.R.S. R.P organized the data and made initial draft with the guidance of N.R.P. The manuscript was modified and improvised to the final version through contributions of all authors. All authors have given approval to the final version of the manuscript.